\documentclass[AMA,STIX2COL,Linenumbersoff,sort,compress,oneside]{MRM}
\articletype{Research Article}

\received{}
\revised{}
\accepted{}
\usepackage{color} %
\definecolor{blue}{rgb}{0,0,0.8}
\definecolor{fuchsia}{rgb}{0.5,0,0.8}
\definecolor{red}{rgb}{0.8,0,0}
\definecolor{green}{rgb}{0,0.4,0}
\usepackage{times}
\usepackage{amssymb}
\usepackage{siunitx}
\usepackage{upgreek}
\usepackage{ulem}

\usepackage{amsmath}
\usepackage{amsfonts}
\usepackage{braket}
\usepackage{fancyhdr}
\usepackage{multirow}
\usepackage{graphicx}
\usepackage{float}

\newcommand{\q}{\mathbf{q}}

\renewcommand{\mathbf}[1]{\textbf{#1}}

\begin{document}

\title{Zero-Shell Imaging (ZSI): \\ Microstructure-informed undersampling of diffusion MRI}

	\author[1]{Santiago Coelho}{\orcid{0000-0002-1039-4803}}
	\author[1]{Els Fieremans}{\orcid{0000-0002-1384-8591}}
	\author[1]{Dmitry S. Novikov}{\orcid{0000-0002-4213-3050}}

	\authormark{\textsc{COELHO et al.}}

	\address[1]{\orgdiv{Center for Biomedical Imaging and Center for Advanced Imaging Innovation and Research (CAI$^2$R)}, \orgname{Department of Radiology, New York University School of Medicine}, \orgaddress{\state{New York}, \country{United States}}}

	\corres{Santiago Coelho, 660 First Avenue, New York, NY 10016, USA. \email{Santiago.Coelho@nyulangone.org}}

	\finfo{This work was partially supported by \fundingAgency{National Institutes of Health, National Institute of Biomedical Imaging and Bioengineering} Grant/Award Number: \fundingNumber{P41-EB017183}, \fundingNumber{R01-EB027075}, \fundingNumber{K99-EB036080}, and \fundingNumber{R00-EB036080}, and \fundingAgency{National Institute of Neurological Disorders and Stroke} Grant/Award Number: \fundingNumber{R01-NS088040}.}

\abstract[ABSTRACT]{%
{\normalsize
\section{Purpose}
Diffusion MRI is sensitive to both the microstructure of elementary fiber bundles and their orientation distribution within an imaging voxel. To probe the microstructure, %
conventional acquisitions repeat a shell of $\sim10$--$100$ gradient directions at every combination of diffusion weighting, diffusion time, and other scan parameters. This repeated angular sampling limits the acquisition space that can be explored within a given scan time. We introduce Zero-Shell Imaging (ZSI) to recover the signal without complete shells, enabling the acquisition of many MRI contrasts in one diffusion scan. 
\section{Methods}
When fiber populations within a voxel share microstructural properties, measurements can be described by an acquisition-dependent fiber response kernel convolved with a common fiber orientation distribution. ZSI represents the kernel using a sparse basis constructed from synthetic responses. This compact representation enables joint estimation across diffusion weightings and directions without requiring shells, yielding voxelwise signal spherical harmonic coefficients and rotational invariants for arbitrary microstructure.
\section{Results}
A small number of basis functions accurately represents both training and unseen kernel families, with approximation errors below the evaluated noise. In vivo, ZSI recovers rotational invariants of degrees $\ell=0,2,4$ across 550 diffusion-weighting and diffusion-time combinations, each one acquired with a single unique direction. The ZSI-reconstructed signal closely matches the fully-acquired shell references in white and gray matter. 
The spherical convolution signal structure is corroborated by the approximate $(2\ell+1)$-fold multiplets in the singular value spectrum across measurements and voxels.  
\section{Conclusion}
ZSI recovers the diffusion-weighted signal for all directions and scan parameters without prescribing a microstructure model. 
Replacing complete shells with single-direction measurements reduces the directional sampling burden by one to two orders of magnitude relative to shell-based coverage of the same scan parameters. This allows one to invest the acquisition time in a broader multidimensional sampling, avoiding the redundant angular coverage. 
}}
\onecolumn
\maketitle
\twocolumn
\section{Introduction}
\noindent
Diffusion MRI (dMRI) is a non-invasive modality that images tissue architecture by exploiting the random motion of water molecules \cite{JONES2010}.  dMRI probes such motion at a scale of micrometers, far below the millimeter-level resolution of clinical MRI \cite{BEAULIEU2002,KISELEV2017}. This has enabled tissue microstructure imaging, a field that aims to infer microscopic tissue properties from macroscopic MRI measurements \cite{JELESCU2017,NOVIKOV2019,ALEXANDER2019,NOVIKOV2021,KISELEV2021,WEISKOPF2021,LAMPINEN2023}. The goal is not only sensitivity but also the specificity to disease processes that originate at the cellular level, enabling the development of imaging biomarkers for pathological processes \cite{ASSAF2008b}.

A defining feature of the dMRI signal from neuronal tissue  is the anisotropy arising from that of neuronal fibers. Within each macroscopic imaging voxel, water diffuses in multiple fiber bundles with different fiber orientation distributions (FOD). To account for the unknown FODs, dMRI acquisitions are conventionally organized into spherical  \emph{shells} --- sets of $\q$-space measurements acquired at a fixed radius $q=|\q|$, or diffusion weighting $b=q^2 (\Delta-\delta/3)$, but with sufficiently many  directions $\hat\q$ uniformly distributed on a sphere \cite{JONES1999}. Shell-based sampling enables the computation of rotationally invariant signal components, such as spherical means \cite{JESPERSEN2013,KADEN2016} and higher-order rotational invariants\cite{MIRZAALIAN2016,REISERT2017,NOVIKOV2018}, which separate orientation effects from microstructural properties.

The paradigm of shells has shaped dMRI acquisitions for over two decades. While convenient, shells come at a significant cost. Probing tissue microstructure at a new diffusion weighting $b$, diffusion timings $\{\Delta, \delta\}$, echo time $T_E$, inversion time $T_I$, or tensor encoding shape $\beta$  conventionally requires the acquisition of a complete shell, in practice  between 20 and 64, or even 128 directions. Thus, dMRI acquisitions repeatedly oversample the FOD-induced angular dependence while undersampling the multidimensional space of scan parameters $\{b, \beta, T_E, T_I, \Delta, \delta ...\}$ that probe the microstructure of fiber bundles. %
This results in the imbalance: too many measurements sensing the same orientational degrees of freedom, and too little sampling of microstructure.

This sampling imbalance becomes particularly limiting as dMRI expands to include extra encoding dimensions such as diffusion time dependence,
tensor-valued encoding, and relaxometry. In such setups, the dominant contributor to scan time is no longer achieving diversity of diffusion encodings, but the repeated angular sampling required to recover rotationally invariant information at each encoding setting.

This observation motivates a reformulation of dMRI sampling in which rotationally invariant signal components are treated as the primary quantities of interest. Here, we introduce \emph{Zero-Shell Imaging} (ZSI){\cite{COELHO2023}}, a microstructure-informed framework for reconstructing diffusion MRI rotational invariants from sparsely sampled $q$-space without prescribing a voxelwise biophysical kernel model. Assuming a common FOD across acquisition settings $\{b,\beta,T_E,T_I,\Delta,\delta,\ldots\}$, ZSI combines a compact basis for the kernel's acquisition dependence with joint estimation across all measurements. This enables reconstruction of signal rotational invariants without prior knowledge of the voxelwise response kernel or FOD, allowing a broad range of acquisition settings to be explored with only one or a few directions per setting, without requiring complete shells.

We demonstrate the feasibility of ZSI \textit{in vivo} by recovering zeroth- and higher-order rotational invariants across 550 distinct $(b,\,\Delta)$ combinations in the human brain from single-direction acquisitions. The reconstruction uses a fixed singular value decomposition (SVD) basis trained once from simulated response kernels and held fixed across voxels. We test whether this basis transfers beyond its construction library using independent biophysical kernels and microscopic-kurtosis responses not used to define the basis. The reconstructed invariants closely match those obtained from conventional multi-shell acquisitions. Beyond accelerating multidimensional diffusion MRI, ZSI provides reconstructed signals for subsequent kernel--FOD deconvolution and microstructure modeling, and establishes a compact $q$-space representation that naturally extends to joint undersampling and reconstruction across spatial ($k$-space) and diffusion ($q$-space) domains{\cite{COELHO2027}}.

\section{Theory}\label{s:Theory}
\subsection{ZSI assumption: Spherical convolution}\label{ss:Idea}
\noindent
ZSI assumes that the acquisition-dependent fiber response kernel is axially symmetric and shared by all fiber populations within a voxel. Measurements acquired at different \(b\)-values, diffusion times, or other scalar encoding parameters therefore probe the same fiber orientations. Under this assumption, the signal can be written as a convolution over the sphere\cite{TOURNIER2004,ANDERSON2005,TOURNIER2007,JEURISSEN2014,NOVIKOV2018}:
\begin{equation}\label{eq:DWIasConvolution}
	S(b,\hat{\mathbf g}\mid\xi,p_{\ell m})
	=
	\int_{\mathbb S^2}\!\mathrm d\hat{\mathbf n}\,
	\mathcal K(b,\hat{\mathbf g}\cdot\hat{\mathbf n}\mid\xi)\,
	\mathcal P(\hat{\mathbf n}\mid p_{\ell m}),
\end{equation}
where we use the normalized surface measure $\mathrm d\hat{\mathbf n}\equiv\mathrm d\Omega/(4\pi)$, such that $\int_{\mathbb S^2}\mathrm d\hat{\mathbf n}=1$. Here, $b$ and $\hat{\mathbf g}$ define the measurement, $\xi$ denotes the scalar tissue parameters describing the fiber-response kernel $\mathcal K$ (e.g., compartment fractions and diffusivities), and
\begin{equation}\label{FOD}
	\mathcal P(\hat{\mathbf n}\mid p_{\ell m})
	=
	\sum_{\ell=0,2,4,\ldots}\sum_{m=-\ell}^{\ell}
	p_{\ell m}\,Y_{\ell m}(\hat{\mathbf n})
\end{equation}
is the FOD expressed in the spherical-harmonic (SH) basis. We assume antipodal symmetry of the FOD and fiber response, so only even SH degrees contribute. We adopt Racah SH normalization \cite{RACAH1942},
\begin{equation*}
	\int_{\mathbb S^2}\!\mathrm d\hat{\mathbf n}\,
	Y_{\ell m}^{*}(\hat{\mathbf n})
	Y_{\ell' m'}(\hat{\mathbf n})
	=
	\frac{\delta_{\ell\ell'}\delta_{mm'}}{2\ell+1},
\end{equation*}
with $Y_{00}\equiv1$ and $p_{00}\equiv1$, ensuring that $\int_{\mathbb S^2}\mathrm d\hat{\mathbf n}\mathcal P(\hat{\mathbf n})=1$.

ZSI is formulated for multidimensional acquisitions, where repeated directional sampling at each encoding setting limits coverage of the acquisition space within a given scan time. In Eq.~(\ref{eq:DWIasConvolution}), we therefore use $b$ as shorthand for all scalar acquisition parameters, $b\rightarrow\{b,\beta,T_{\mathrm E},T_{\mathrm I},\Delta,\delta,\ldots\}$, while keeping the direction $\hat{\mathbf g}$ explicit. These may include the shape $\beta$ of axially symmetric b-tensors \cite{CORY1990,WESTIN2016,COELHO2019,REISERT2019,COELHO2022}, echo and inversion times probing compartment-specific relaxation
\cite{VERAART2017,LAMPINEN2020,COELHO2024}, and diffusion time $\Delta$ and pulse duration $\delta$ probing structural disorder \cite{NOVIKOV2014,LEE2018,LEE2020,LEE2020b,CHAN2024} and exchange \cite{JELESCU2022,OLESEN2022,NOVIKOV2023,LEE2025}. Their effects enter through the kernel, with the corresponding tissue parameters denoted by $\xi$. When coordinates are written explicitly, as in $(b,\Delta)$, $b$ denotes scalar diffusion weighting.

\subsection{Factorization in the SH basis}\label{ss:SHfactorization}
\noindent
The spherical harmonics representation of a signal
\begin{equation}\label{eq:SHfactorization2}
	S(b,\hat{\mathbf g})=
	\sum_{\ell=0,2,4,\ldots}\sum_{m=-\ell}^{\ell}
	S_{\ell m}(b)Y_{\ell m}(\hat{\mathbf g}) 
\end{equation}
in a Fourier basis on a unit 2-sphere turns the convolution (\ref{eq:DWIasConvolution}) into a product
\begin{equation}\label{eq:SHfactorization}
	S_{\ell m}(b)=\mathcal K_\ell(b\mid\xi)\, p_{\ell m} 
\end{equation}
of SH transform  $p_{\ell m}$ for the FOD,  and 
the Legendre polynomial $P_\ell(\cos\theta) = Y_{\ell0}(\theta)$ projections of the kernel\cite{NOVIKOV2018,REISERT2017}
\begin{equation}\label{eq:KrotInvs}
	\mathcal K_\ell(b\mid\xi)=
	\int_0^1\!\mathrm d\zeta\,
	\mathcal K(b,\zeta\mid\xi)P_\ell(\zeta) \,, 
\end{equation}
such that 
\begin{equation}\label{eq:Kexpansion}
	\mathcal K(b,\hat{\mathbf g}\!\cdot\!\hat{\mathbf n}\mid\xi)
	=\sum_{\ell=0,2,4,\ldots}(2\ell+1)
	\mathcal K_\ell(b\mid\xi)
	P_\ell(\hat{\mathbf g}\!\cdot\!\hat{\mathbf n}) \,.
\end{equation}
Equation (\ref{eq:SHfactorization}) makes the shared angular dependence explicit, as it factorizes the acquisition-dependent kernel components $\mathcal K_\ell$ from the shared FOD without prescribing a functional form to either. Under this factorization, measurements acquired at different scalar settings $\{b, \dots \}$ probe the same orientation distribution through different kernel responses $\mathcal K_{\ell}(b,\dots)$. ZSI exploits this common structure to recover rotational invariants jointly across acquisition settings, even when each setting has insufficient directional sampling for independent estimation. 
Specifically, for any SH degree $\ell$, all $2\ell+1$ coefficients $S_{\ell m}(b)$, $m=-\ell, \dots, \ell$,  have the same dependence on $b$. Thus, for each $\ell$, the matrix with entries $S_{\ell m}(b_i)$, whose rows index acquisition settings $i$ and columns index $m$, has rank at most one \cite{CHRISTIAENS2020}. As we will see below, measurements at different settings probe the same angular coefficients $p_{\ell m}$, even when no setting contains enough directions $\hat{\mathbf g}$ for an independent SH fit.

\subsection{Smooth, low-dimensional kernel representation}\label{ss:basis_factorization}
\noindent
Our aim is to recover signal rotational invariants, proportional to the magnitude of (\ref{eq:KrotInvs}), without prescribing a biophysical model for the voxelwise kernel. Recovering these from angularly undersampled measurements requires a compact representation of their variation across $b$. We exploit their smooth acquisition dependence over the range of interest\cite{COELHO2026} and write, for each even SH order, 
\begin{equation}\label{eq:KernelBasis}
	\mathcal K_\ell(b\mid\xi)\simeq
	\sum_{n=1}^{N_\ell}s^{(\ell)}_n\,u^{(\ell)}_n(b)\,v^{(\ell)}_n(\xi),
\end{equation}
where the functions $u^{(\ell)}_n(b)$ depend only on the acquisition $\{b, \dots \}$, the functions $v^{(\ell)}_n(\xi)$, depend only on the tissue, and $s^{(\ell)}_n$ are the singular values. Equation~(\ref{eq:KernelBasis}) can be viewed as an SVD of the kernel projection $\mathcal K_\ell(b\mid\xi)$ in the variables $b$ and $\xi$, truncated at $N_\ell$ terms. The singular values $s^{(\ell)}_n$ decrease fast\mbox{\cite{COELHO2026}} with $n$ for a kernel that is analytical in $b$ within a domain in a complex plane \mbox{\cite{QUINN2019}} (rationalizing the origins of {\it sparsity}), such that a small $N_\ell\sim 1$ suffices, see Fig.~\ref{fig:kernel_chebyshev_validation}.

Substituting Eq.~(\ref{eq:KernelBasis}) into Eq.~(\ref{eq:SHfactorization}) and expanding the directional signal gives
\begin{equation}\label{eq:signal_dictionary}
	\begin{aligned}
	S(b,\hat{\mathbf g}\mid\xi,p_{\ell m})
	&\simeq\sum_{n,\ell,m}
	\underbrace{u^{(\ell)}_n(b)\,Y_{\ell m}(\hat{\mathbf g})}_{\alpha_{n\ell m}}\,
	\underbrace{s^{(\ell)}_n\,v^{(\ell)}_n(\xi)\,p_{\ell m}}_{\gamma_{n\ell m}}\\
	&\equiv\sum_{n=1}^{N_\ell}\sum_{\ell=0}^{\ell_{\max}}\sum_{m=-\ell}^{\ell}\!\alpha_{n\ell m}(b,\hat{\mathbf g})\,\gamma_{n\ell m}(\xi,p_{\ell m}),\\
	\end{aligned}
\end{equation}
where the sum includes even SH degrees $\ell\le\ell_{\max}$ and $m=-\ell,\ldots,\ell$. The fixed functions $\alpha_{n\ell m}(b,\hat{\mathbf g})$ contain the acquisition dependence, while the coefficients $\gamma_{n\ell m}$ contain the voxelwise unknowns. Equation~(\ref{eq:signal_dictionary}) coincides with Eq.~(21) of protocol-independent parameter estimation (PIPE) \cite{COELHO2026}. PIPE maps the coefficients $\gamma_{n\ell m}$ of each voxel onto the parameters of a specific model that determines the decomposition (\ref{eq:KernelBasis}). ZSI determines the signal rotational invariants without prescribing a voxelwise biophysical kernel model; these invariants can subsequently be used to estimate tissue-specific model parameters.

\subsection{SVD of the signal: rank and multiplets}\label{ss:svd_multiplets}
\noindent
The fundamental Eq.~(\ref{eq:signal_dictionary}) allows us to make a few observations\cite{COELHO2023}  about the signal matrix $\mathbf S(b,\hat{\mathbf g}\mid\xi,p_{\ell m}) \in\mathbb R^{N_{\mathrm{meas}}\times N_{\mathrm{vox}}}$, whose rows index measurements and columns index voxels, without the knowledge of the microstructure model for the response kernel. 
First, up to the accuracy of Eq.~(\ref{eq:KernelBasis}), the truncated representation (\ref{eq:signal_dictionary}) contains $d$ basis functions $\alpha_{n\ell m}$, which bound the rank of the corresponding noise-free signal matrix $\mathbf S$:
\begin{equation}\label{eq:d}
\begin{gathered}
\operatorname{rank}(\mathbf S)\le d=\sum_{\ell}(2\ell+1)N_\ell\,.
\end{gathered}
\end{equation}
Equality requires independent design columns and voxel coefficients spanning all $d$ dimensions.

\begin{figure}[htbp]
	\centering
	\includegraphics[width=1.0\columnwidth]{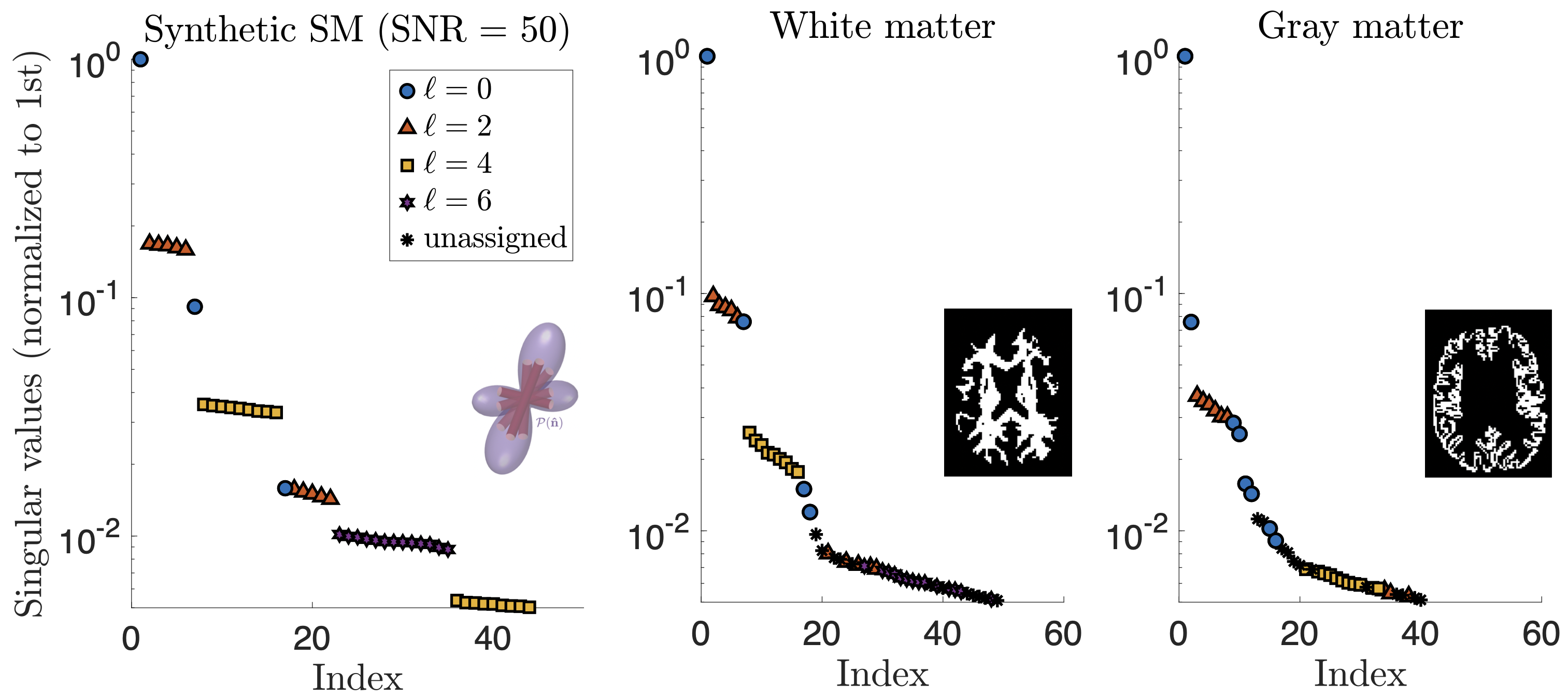}
	\caption[caption FIG 1]{Empirical validation of the low-dimensional angular structure predicted by spherical convolution. Left: singular values of synthetic Standard Model (SM) signals at SNR $=50$, showing the expected $(2\ell+1)$-fold multiplets associated with even spherical-harmonic degrees $\ell=0,2,4,6,\ldots$. Middle and right: singular value decompositions performed independently on measurement $\times$ voxel matrices formed from white-matter (WM) and gray-matter (GM), respectively. The empirical spectra exhibit an approximate organization into the same angular multiplets, with singular values normalized to the leading component. Approximate multiplets require sampling and voxel-ensemble statistics that approximately preserve rotational symmetry.%
	}
	\label{fig:svd_multiplets_validation}
\end{figure}

Second, approximate $(2\ell+1)$-fold multiplets arise when the sampling (rows) and joint kernel--FOD ensemble (columns) approximately preserve rotational symmetry. Balanced angular sampling across $b$ and approximately isotropic FOD axes, with kernel statistics independent of orientation, support this structure. This organization reflects the underlying SO(3) rotational symmetry in three dimensions, akin to the angular-momentum multiplets underlying the orbital structure of the Periodic Table. The observed spectra in Fig.~\ref{fig:svd_multiplets_validation} provide an empirical test of this prediction; the analysis follows below, and the observations are described in Results. This tests the angular organization implied by spherical convolution, while ZSI invariant reconstruction exploits the spherical-convolution structure. 

Third, the multiplets can become non-degenerate due to noise repulsion, non-axisymmetric fiber responses\cite{COELHO2027}, uneven directional sampling for each $b$ or voxels having preferential tissue orientations.

Fourth, each degree $\ell$ contributes at most $N_\ell$ multiplets, one for each term of Eq.~(\ref{eq:KernelBasis}). Their singular values decrease as fast as $s^{(\ell)}_n$ decreases with $n$. Few multiplets then exceed the noise level, and the signal is sparse in the functions $\alpha_{n\ell m}$. The synthetic signals of Fig.~\ref{fig:svd_multiplets_validation} show more than one multiplet at each of $\ell=0$, 2 and 4. For the experimental comparison, we performed an SVD independently on the WM and GM signal matrices and characterized each empirical component using its angular SH projection energies.

\subsection{Fixed-basis and oblique projectors}\label{ss:fixed_basis}\label{ss:oblique}
\begin{figure*}[htbp]
 \centering
 \includegraphics[width=\textwidth]{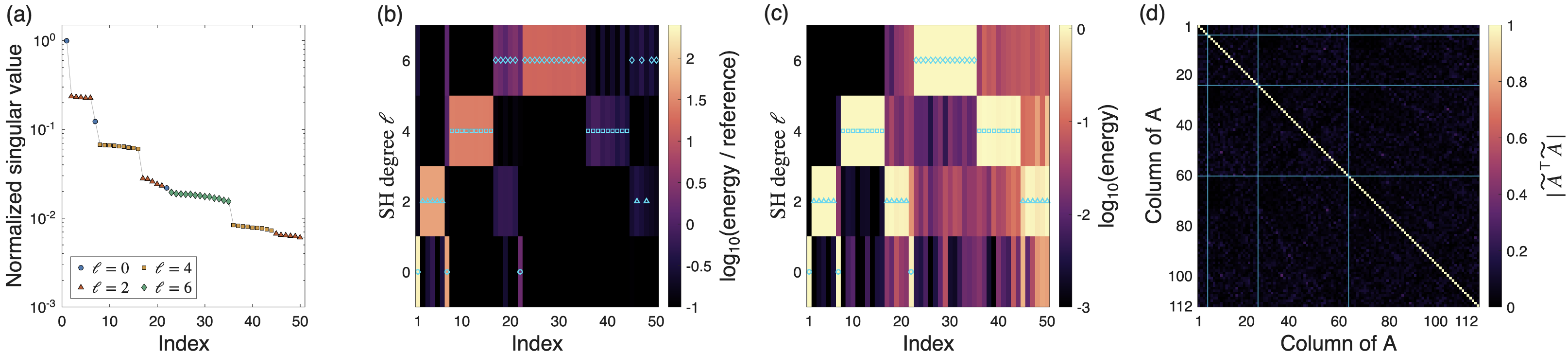}
 \caption{
 Singular value decomposition and joint degree separation under zero-shell sampling, retaining $\ell=0,2,4,6$ ($\mathrm{SNR}=50$). (a) First 50 signal singular values, normalized to the first; markers identify the degree with the largest oblique component energy in panel~c. (b,c) Degree-resolved projection energies of the corresponding unit-norm left singular vectors: angular SH-only enrichment relative to the random-vector reference $(2\ell+1)/250$ (b), and oblique component energies from the joint unregularized radial--angular fit (c). Colors show $\log_{10}$ values; cyan circles, triangles, squares and diamonds mark column maxima at $\ell=0,2,4,6$, respectively. Angular-only enrichment can disagree with the dominant joint-fit degree. (d) Full absolute Gram of the 112-column design used in panel~c with four radial basis functions per $\ell$. Columns have unit norm and follow $(\ell,n,m)$; cyan lines delimit degrees. The largest displayed cross-degree entry is $0.307$.
 	}
 \label{fig:oblique}
\end{figure*}

\noindent
Sections~\ref{ss:Idea} to \ref{ss:svd_multiplets} describe the ideal signal. The remaining part of the Theory describes how to estimate the coefficients $\gamma_{n\ell m}$ from non-shelled data. The original ZSI implementation\mbox{\cite{COELHO2023}} simultaneously estimated the basis functions and their weights from the SVD of the measured signals. This empirical basis depends on noise and the composition of the voxel ensemble, and its singular vectors can mix SH degrees, see Fig. \ref{fig:oblique}. Here, we fix the functions $u^{(\ell)}_n$ before voxelwise coefficient estimation, so that each function $\alpha_{n\ell m}$ of Eq.~(\ref{eq:signal_dictionary}) has a known SH degree.

\begin{figure*}[htbp]
	\centering
	\includegraphics[width=\textwidth]{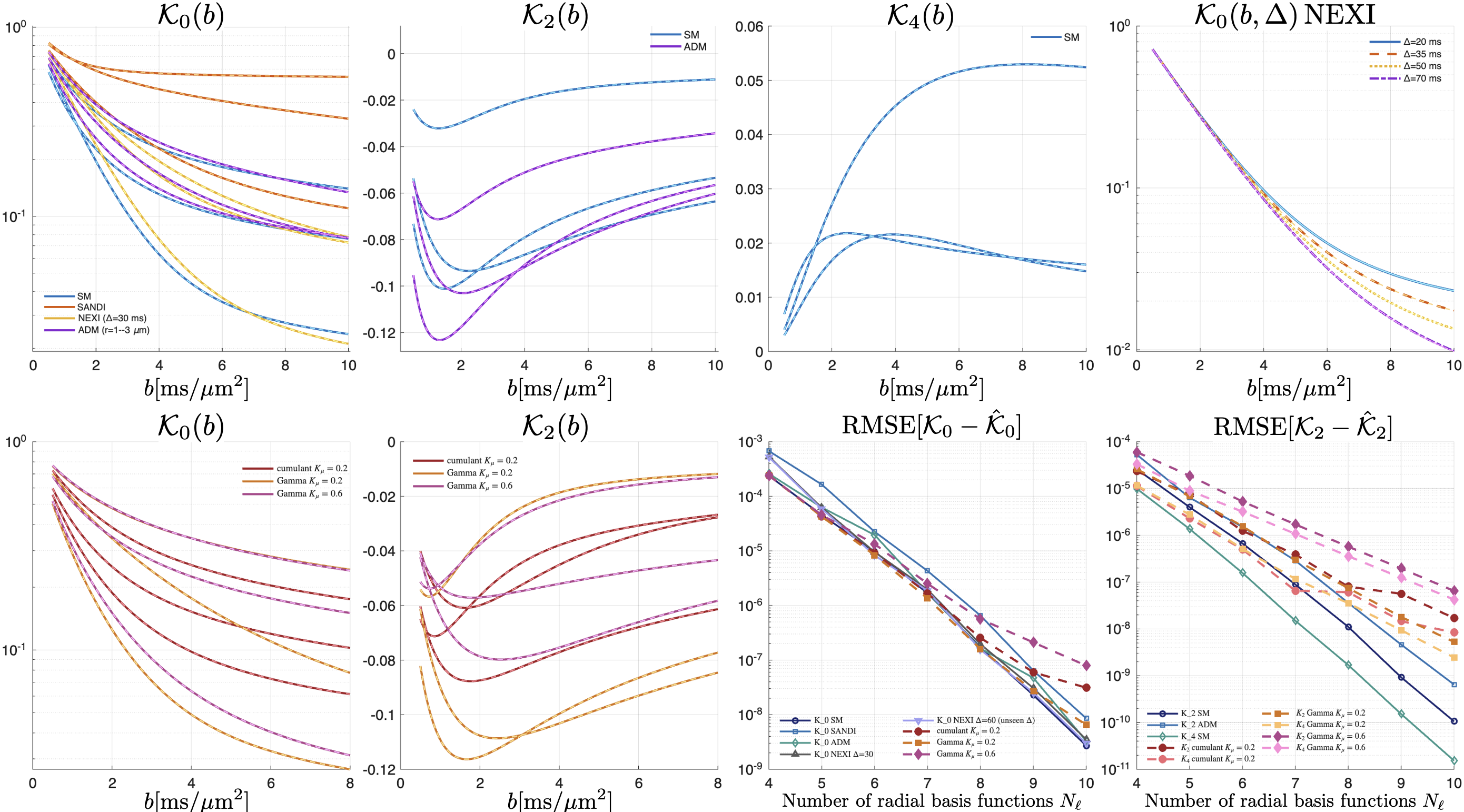}
	\caption[caption FIG 2]{
	Fixed-basis approximation of kernel projections. Top row: examples of $\mathcal K_0(b)$, $\mathcal K_2(b)$ and $\mathcal K_4(b)$ from the indicated model families, and time-dependent NEXI $\mathcal K_0(b,\Delta)$. Bottom left: responses with microscopic kurtosis, absent from training. Colored curves show reference responses; lighter dashed overlays show approximations with six radial modes per degree. Bottom right: median root-mean-square approximation errors over 200 test realizations as $N_\ell$ increases from 4 to 10, including unseen axon-diameter (ADM) and microscopic-kurtosis responses and NEXI at an unseen diffusion time.}
	\label{fig:kernel_chebyshev_validation}
\end{figure*}

We construct $u^{(\ell)}_n$ offline by applying an SVD to simulated libraries of kernel projections, separately for each $\ell$, over the acquisition dimensions and ranges of interest. The basis is then held fixed across voxels. Its construction, interpolation to the acquired coordinates, and validation are described in Sec.~\ref{sec:ndsvd_library}. Smooth acquisition dependence motivates a compact representation \mbox{\cite{QUINN2019}}; its accuracy for responses inside and outside the construction library is tested in Fig.~\ref{fig:kernel_chebyshev_validation}.

The shared radial basis $u^{(\ell)}_n(b)$ connects measurements across acquisition settings. For a given protocol, the functions $\alpha_{n\ell m}$ can be evaluated before the scan to form a design matrix with columns grouped by SH degree,
\begin{equation}\label{eq:design_blocks}
 \mathsf A=\big[\,\mathsf A_0\,\big|\,\mathsf A_2\,\big|\,\cdots\,\big|\,\mathsf A_{\ell_{\max}}\,\big],
 \qquad
 [\mathsf A_\ell]_{i,(nm)}=\alpha_{n\ell m}(b_i,\hat{\mathbf g}_i).
\end{equation}
In each voxel, Eq.~(\ref{eq:signal_dictionary}) becomes $\mathbf s\simeq\mathsf A\boldsymbol\gamma$, where $\mathbf s$ is the vector of the $N_{\mathrm{meas}}$ measurements $S(b_i,\hat{\mathbf g}_i)$ and $\boldsymbol\gamma$ is the vector of all coefficients $\gamma_{n\ell m}$. The linear least-squares estimate is
\begin{equation}\label{eq:C_ls}
 \widehat{\boldsymbol\gamma}_{\mathrm{LS}}
 =\mathsf A^{+}\mathbf s
 =\arg\min_{\boldsymbol\gamma}\|\mathbf s-\mathsf A\boldsymbol\gamma\|^2,
\end{equation}
where $\mathsf A^{+}$ is the pseudoinverse. This closed-form fit estimates all $d$ coefficients jointly and corresponds to Eq.~(22) of PIPE \cite{COELHO2026}. Its degree-$\ell$ signal contribution is
\begin{equation}\label{eq:oblique_projector}
 \begin{gathered}
 \widehat{\mathbf s}^{(\ell)}_{\mathrm{LS}}
 =\mathsf A_\ell\mathsf E_\ell\mathsf A^{+}\mathbf s
 \equiv\Pi_\ell\mathbf s,\\
 \Pi_\ell^2=\Pi_\ell,\qquad
 \Pi_\ell\mathsf A_{\ell'}=\delta_{\ell\ell'}\mathsf A_{\ell'},
 \end{gathered}
\end{equation}
where $\mathsf E_\ell$ selects the degree-$\ell$ coefficients $\widehat\gamma_{n\ell m}$ of $\widehat{\boldsymbol\gamma}_{\mathrm{LS}}$. The reconstructed component has entries $[\,\widehat{\mathbf s}^{(\ell)}_{\mathrm{LS}}\,]_i=\sum_{n,m}\widehat\gamma_{n\ell m}\,\alpha_{n\ell m}(b_i,\hat{\mathbf g}_i)$, corresponding to the degree-$\ell$ terms of Eq.~(\ref{eq:signal_dictionary}). On the fitted signal space, $\Pi_\ell$ leaves the degree-$\ell$ contribution unchanged and annihilates contributions from the other degree blocks.

The projector $\Pi_\ell$ is generally oblique. It projects onto the range of $\mathsf A_\ell$ along the span of the remaining blocks, since the blocks with different $\ell$ are not mutually orthogonal. For real SH, the Gram matrix of the design is
\begin{equation}\label{eq:Gram}
	\begin{aligned}
		\big[\mathsf A^{\!\top}\mathsf A\big]_{(n\ell m),(n'\ell'm')}
		=\sum_{i=1}^{N_{\mathrm{meas}}}
		&u^{(\ell)}_n(b_i)\,u^{(\ell')}_{n'}(b_i)\\
		&\times Y_{\ell m}(\hat{\mathbf g}_i)\,Y_{\ell'm'}(\hat{\mathbf g}_i),
	\end{aligned}
\end{equation}
which depends only on the acquisition and fixed basis. For complete shells, the sum over directions $\hat{\mathbf g}_i$ at each $b$ is proportional to $\delta_{\ell\ell'}\delta_{mm'}$. The blocks $\mathsf A_\ell$ then decouple, and $\Pi_\ell$ becomes an orthogonal projector. Under zero-shell sampling, one or a few directions per $b$, these entries generally remain, and the joint fit accounts for their coupling.

Figure~\ref{fig:oblique}a shows the approximate multiplet structure of the empirical signal spectrum. The corresponding singular vectors contain both radial and angular variation: their angular SH enrichment (panel~b) need not identify the dominant degree in the joint radial--angular decomposition (panel~c). This motivates estimating degree contributions jointly using a fixed radial--angular basis with known SH degrees. The corresponding design Gram matrix (panel~d) shows the coupling among the sampled basis functions.

For independent, equal-variance measurement noise, the linear coefficient estimate has covariance $\sigma^2(\mathsf A^{\!\top}\mathsf A)^{-1}$, where $\sigma^2$ is the noise variance. Recovery therefore depends on the conditioning of the full design, including correlations within degree blocks.

The projector identities and covariance above assume a full-column-rank design and an unconstrained, unregularized fit. The rank-one constraint and regularization used in the reconstruction are introduced next (Sec.~\ref{sec:parameter_estimation}).

\subsection{Rank-one parameter estimation}\label{sec:parameter_estimation}
\noindent
The linear estimate (\ref{eq:C_ls}) treats all coefficients $\gamma_{n\ell m}$ as independent unknowns. However, the spherical convolution links radial and angular dependence through the factorization
\begin{equation}\label{eq:gamma_fact}
 \gamma_{n\ell m}=s^{(\ell)}_n v^{(\ell)}_n p_{\ell m}.
\end{equation}
At each degree $\ell$, the coefficient matrix becomes an outer product of radial and angular vectors, giving rank at most one in the indices $n$ and $m$. 
For a nonzero block, this reduces the number of independent parameters from $N_\ell(2\ell+1)$ to $N_\ell+(2\ell+1)-1$. The subtraction accounts for the arbitrary scale that can be transferred between $s^{(\ell)}_n v^{(\ell)}_n$ and $p_{\ell m}$ without changing their product.

We enforce the rank-one constraint by jointly estimating the radial factors $s^{(\ell)}_n v^{(\ell)}_n$ and angular coefficients $p_{\ell m}$. The problem is bilinear and generally has no closed-form solution. We use alternating regularized least squares: each update is a linear fit over all degrees with either set of factors held fixed. The estimate is nonlinear in $\mathbf s$ and can depend on initialization, with no guarantee of reaching a global minimum; its degree-$\ell$ contribution is generally not the fixed projection $\Pi_\ell\mathbf s$. The initialization, penalties, normalization, and stopping criterion are given in Sec.~\ref{sec:estimation_implementation}.

Jointly estimating these factors generally differs from first computing the linear estimate and then taking a rank-one SVD approximation of each coefficient block. Their relationship can be understood by expressing the measurement residual relative to $\widehat{\boldsymbol\gamma}_{\mathrm{LS}}$ of Eq.~(\ref{eq:C_ls}):
\begin{equation}\label{eq:pythagoras}
		\|\mathbf s-\mathsf A\boldsymbol\gamma\|^2
		=\|\mathbf s-\mathsf A\widehat{\boldsymbol\gamma}_{\mathrm{LS}}\|^2 +(\boldsymbol\gamma-\widehat{\boldsymbol\gamma}_{\mathrm{LS}})^{\!\top}
		\mathsf A^{\!\top}\mathsf A
		(\boldsymbol\gamma-\widehat{\boldsymbol\gamma}_{\mathrm{LS}}).
\end{equation}
Since the first term is independent of $\boldsymbol\gamma$, minimizing the residual under the rank-one constraint is equivalent to finding rank-one coefficients closest to $\widehat{\boldsymbol\gamma}_{\mathrm{LS}}$ in the Gram metric $\mathsf A^{\!\top}\mathsf A$. This distance measures changes in the predicted signal. Separate rank-one SVD approximations instead minimize Euclidean coefficient distances within each degree and are also nonlinear in $\mathbf s$. Both cross-degree coupling and within-degree weighting can distinguish these objectives, so degree-block orthogonality alone does not ensure agreement.

The identity (\ref{eq:pythagoras}) holds for any $\boldsymbol\gamma$ because the linear-fit residual is orthogonal to the design: $\mathsf A^{\!\top}(\mathbf s-\mathsf A\widehat{\boldsymbol\gamma}_{\mathrm{LS}})=0$. Regularization adds penalties to this residual objective. For noise-free signals exactly represented by the design and satisfying the rank-one constraint, both unregularized formulations share the same zero-residual solution.

\subsection{Constructing rotational invariants}\label{ss:rotational_invariants}
\noindent
Once the coefficients $\widehat\gamma_{n\ell m}$ have been estimated, the signal SH coefficients at any arbitrary $b$ are obtained by evaluating the fixed basis functions:
\begin{equation}\label{eq:SHfromC}
	\widehat S_{\ell m}(b)
	=
	\sum_{n=1}^{N_\ell}
	\widehat\gamma_{n\ell m}\,u^{(\ell)}_n(b).
\end{equation}
Under the Racah convention, the signal and FOD rotational invariants\cite{NOVIKOV2018} are
\begin{equation}\label{eq:RotInvsfromC}
	\begin{aligned}
		\widehat S_\ell(b)
		&=\frac{1}{2\ell+1}
		\sqrt{\sum_{m=-\ell}^{\ell}|\widehat S_{\ell m}(b)|^2},\\
		p_\ell
		&=\frac{1}{2\ell+1}
		\sqrt{\sum_{m=-\ell}^{\ell}|p_{\ell m}|^2}.
	\end{aligned}
\end{equation}
Combining this with Eq.~(\ref{eq:SHfactorization}) gives $S_\ell(b)=|\mathcal K_\ell(b)|p_\ell$. 
For a perfectly aligned fiber population, $p_\ell=1$, and the chosen normalization yields $S_\ell(b)=|\mathcal K_\ell(b)|$.

Although $p_\ell$ is unknown for a general FOD, the signal invariants follow directly from the estimated coefficients $\widehat\gamma_{n\ell m}$, without requiring knowledge of the kernel or FOD. By estimating these coefficients jointly across all $(b,\hat{\mathbf g})$, ZSI recovers the signal SH coefficients and rotational invariants without requiring fully sampled shells.

\begin{figure}[htbp]
	\centering
	\includegraphics[width=1.0\columnwidth]{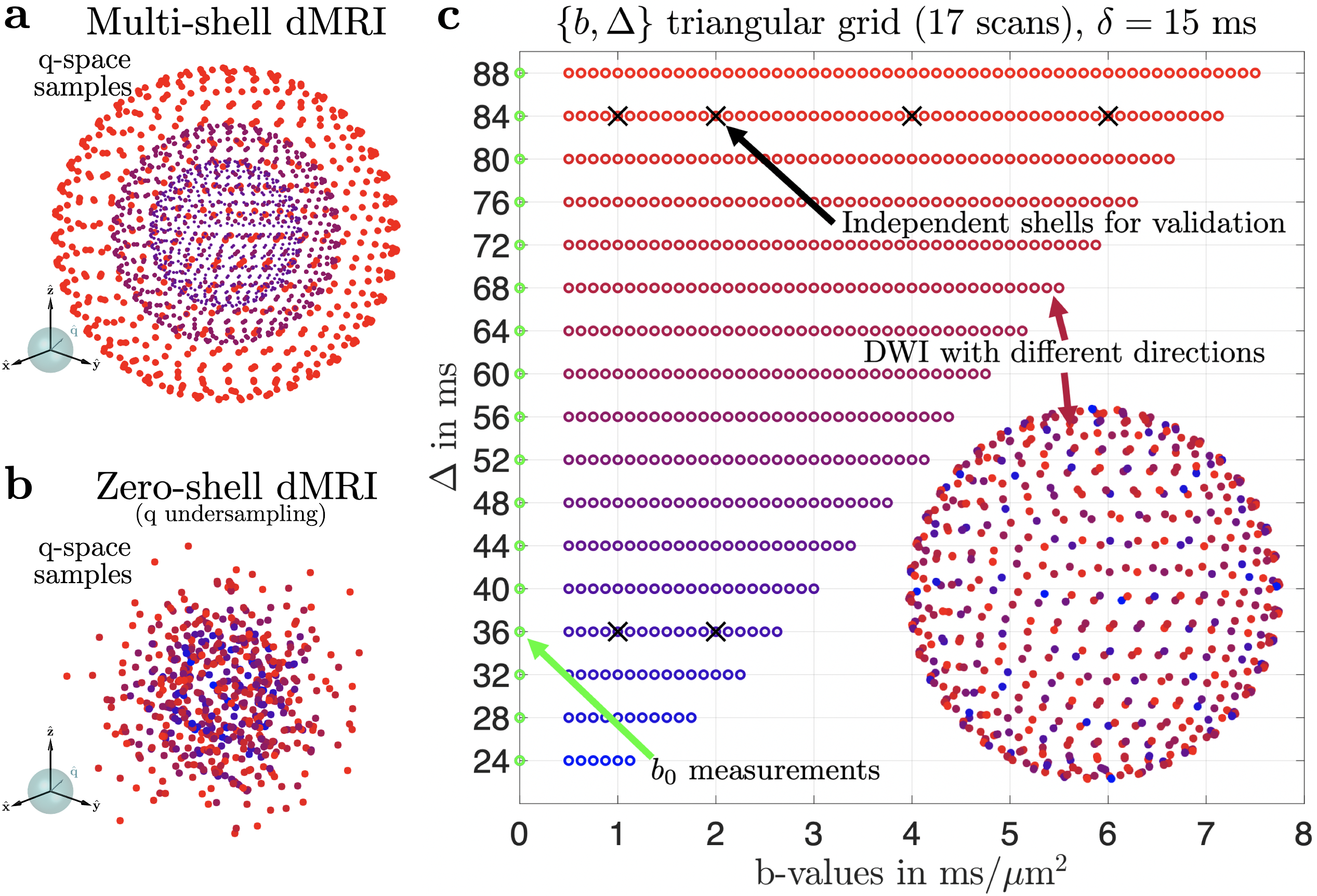}
	\caption[caption FIG 3]{a) Schematic representing how multi-shell acquisitions span the q-space. b) By removing the shell constraint, ZSI can be applied to arbitrarily sampled q-space points. c) Diagram showing all combinations of experimental parameters $\{b,\,\Delta\}$ that were measured together with the single directions used for each. In black crosses, we denote the 6 complete shells that were acquired for validation purposes.}\label{fig:protocol}
\end{figure}

\section{Methods}
\noindent
\subsection{MRI experiments}
\noindent
A healthy volunteer (male, 25 years old) was scanned on a 3T MRI system (Siemens Magnetom Prisma) using a 32-channel head coil after providing informed consent. A monopolar PGSE diffusion-weighted sequence (Siemens WIP-511E) was used to acquire 550 diffusion-weighted images (DWIs), each corresponding to a unique combination of diffusion weighting and diffusion time, defined by $\{b,\,\Delta\}$. The protocol covered the ranges $b \in [0.5, 7.5]\,\mathrm{ms/\mu m^2}$ and  $\Delta \in [24, 88]\,\mathrm{ms}$, sampled on a triangular grid (Fig.~\ref{fig:protocol}~), with a total acquisition time of $t_\mathrm{acq} = 55\,\mathrm{min}$. The gradient pulse duration was $\delta = 15\,\mathrm{ms}$. Imaging parameters were: spatial resolution $= 2 \times 2 \times 2\,\mathrm{mm}^3$, $\mathrm{TE} = 120\,\mathrm{ms}$,  $\mathrm{TR} = 5\,\mathrm{s}$, bandwidth $= 2275\,\mathrm{Hz/Px}$,  GRAPPA acceleration factor $R = 2$, partial Fourier $= 6/8$, and multiband factor $= 2$.

Gradient directions were uniformly distributed on the sphere and randomly assigned to the different $(b,\Delta)$ combinations, such that each diffusion encoding was  acquired with a single gradient direction. For validation purposes, six fully sampled shells were additionally acquired at $(b[\mathrm{ms/\mu m^2}],\,\Delta[\mathrm{ms}],\,N_\mathrm{dirs})$ $=$ $\{(1,36,24)$; $(2,36,48)$; $(1,84,24)$; $(2,84,48)$; $(4,84,48)$; $(6,84,60)\}$, with an additional acquisition time of $t_\mathrm{acq} = 25\,\mathrm{min}$.

\subsection{Image pre-processing}
\noindent
Complex-valued data were reconstructed, followed by phase estimation and unwrapping prior to denoising \citep{LEMBERSKIY2019}. Denoising was performed using the Marchenko-Pastur principal component analysis (MP-PCA) method \citep{VERAART2016} applied to the real component of the phase-corrected data, thereby reducing Rician noise-floor bias. Denoised images were subsequently corrected for Gibbs ringing artifacts, accounting for partial Fourier acquisition, using sub-voxel shift resampling \citep{LEE2021}. Images were rigidly aligned and jointly corrected for eddy current distortions and subject motion using extrapolation-based references \citep{NILSSON2015}. No additional EPI distortion correction was applied.

\subsection{Basis construction and validation}\label{sec:ndsvd_library}
\noindent
For the $(b,\Delta)$ acquisition, the library combined 10,000 kernel realizations each from the Standard Model (SM) \cite{NOVIKOV2018}, Neurite Exchange Imaging (NEXI) \cite{JELESCU2022}, and soma and neurite density imaging (SANDI) \cite{PALOMBO2020}, evaluated on a grid of 121 $b$-values and nine diffusion times. NEXI and SANDI contributed to $\ell=0$; higher degrees used SM only.

For each SH degree, kernel matrices had acquisition coordinates in rows and parameter realizations in columns. We normalized columns to unit Euclidean norm and retained the first $N_\ell=8$ left singular vectors $u^{(\ell)}_n$. For evaluation between grid points, each mode was fitted with a linear combination of exponentials in $b$ and Chebyshev polynomials in $\Delta$ using truncated-SVD least squares on the library grid. These interpolation coefficients remained fixed during voxelwise estimation.

Validation experiments used independent realizations of the training models and two response classes excluded from training: a finite axon-diameter model \cite{NEUMAN1974} and SM-based microscopic-kurtosis kernels (Fig.~\ref{fig:kernel_chebyshev_validation}). For the latter, Gaussian intra- and extra-neurite responses were replaced by either a truncated cumulant response, $\exp[-bD+(bD)^2K_\mu/6]$ with isotropic $K_\mu=0.2$, or a gamma-distributed diffusivity response, $[1+bDK_\mu/3]^{-3/K_\mu}$, with $K_\mu=0.2$ or $0.6$, where $D$ is the direction-dependent compartment diffusivity. Validation libraries matched the dimensions of each test, using $b$-only libraries for fixed $\Delta$. A library trained at $\Delta=30\,\mathrm{ms}$ was additionally tested on NEXI at $\Delta=60\,\mathrm{ms}$. We reported the median root-mean-square approximation error over 200 test realizations for $N_\ell=4\hdots10$.

\begin{figure*}[htbp]
	\includegraphics[width=\textwidth]{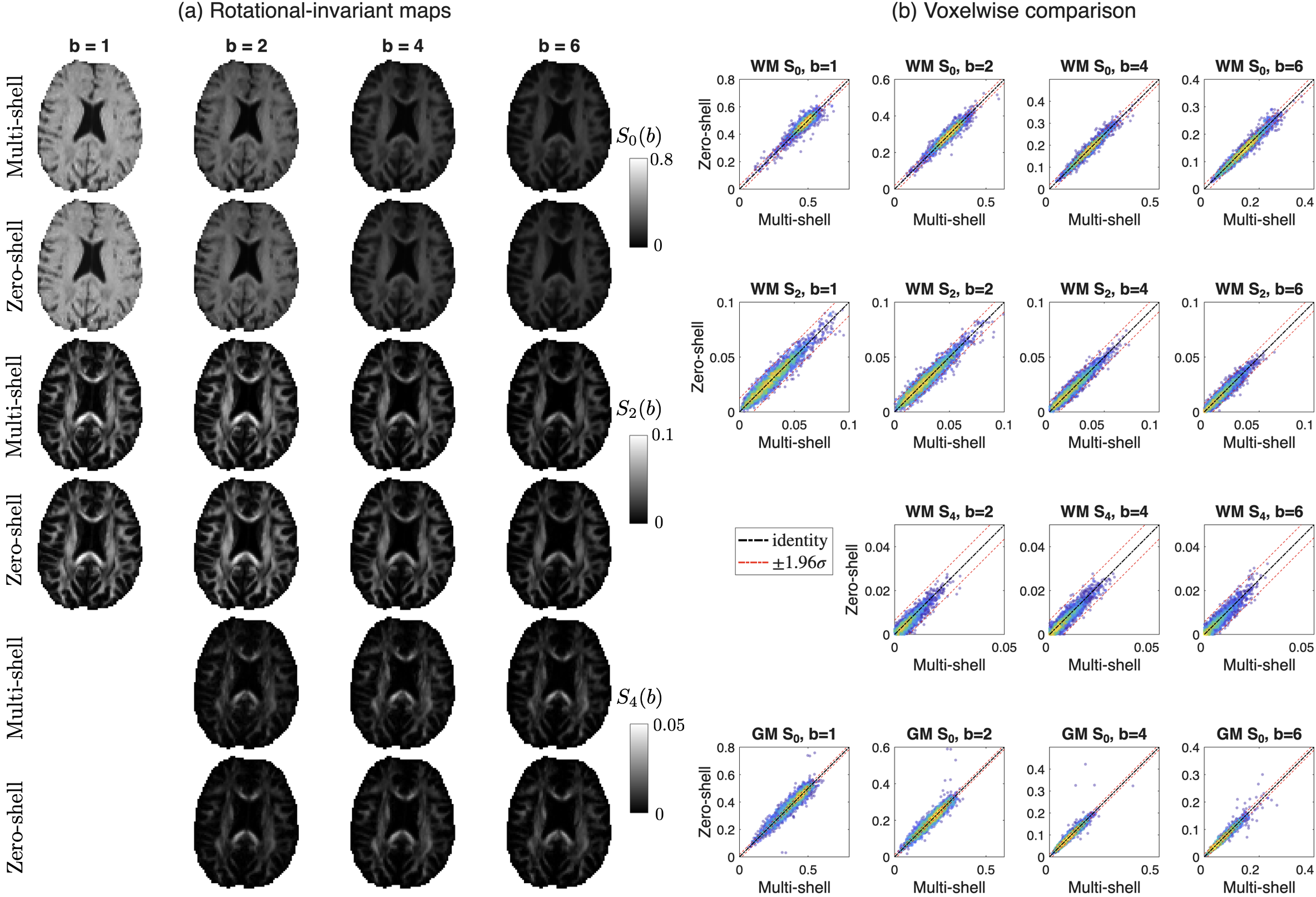}
	\caption{Comparison of normalized rotational invariants reconstructed with zero-shell imaging (ZSI) and estimated from the independent multi-shell (MS) reference at $\Delta=84\,\mathrm{ms}$. (a) Representative axial maps of $S_0$, $S_2$, and $S_4$, with paired MS and ZSI rows and shared intensity scales within each degree. (b) Voxelwise comparisons in WM for $\ell=0,2,4$ and in GM for $\ell=0$, showing up to 3000 randomly selected voxels per panel. The $\ell=4$ MS reference is unavailable at $b=1$. Black lines show identity; red dashed lines are offset by $\pm1.96\bar{\sigma}_\ell$, where $\bar{\sigma}_\ell$ is the mean MS reference noise level in the corresponding tissue, using $\sigma_\ell=\sigma_{\mathrm{DWI}}/\sqrt{N_{\mathrm{dirs}}(2\ell+1)}$ for normalized signals. These guides describe the reference noise, not voxelwise confidence intervals for the ZSI--MS difference. Diffusion weighting is in $\mathrm{ms}/\mu\mathrm{m}^2$.}
	\label{fig:rotinvs_validation_scatter}
\end{figure*}

\subsection{Voxelwise estimation and regional analysis}\label{sec:estimation_implementation}
\noindent
We evaluated the fixed basis at the acquired coordinates and combined it with real Racah-normalized SH ($\ell=0,2,4$) to form $\mathsf A$ [Eq.~(\ref{eq:design_blocks})]. Each voxel was fitted independently using the rank-one approach of Sec.~\ref{sec:parameter_estimation}.

Initialization used an unconstrained regularized linear fit with $\mathsf A$. For each degree, a rank-one SVD of the resulting acquisition-by-angular signal matrix provided the angular coefficients and acquisition dependence; projecting the latter onto the fixed basis initialized $s^{(\ell)}_n v^{(\ell)}_n$.

Each iteration updated all radial factors with angular coefficients fixed, then all angular coefficients with radial factors fixed, using regularized linear least squares across all degrees. The respective penalties were $\sum_{\ell n}\lambda_\ell|s^{(\ell)}_n v^{(\ell)}_n|^2$ and $10^{-3}\sum_{\ell m}\lambda_\ell|p_{\ell m}|^2$, with $\lambda_\ell=10^{-6}$. After each iteration, angular vectors were normalized to unit Euclidean norm, absorbing their norms into the radial factors to preserve $\gamma_{n\ell m}$. This numerical normalization does not identify the physical FOD coefficients. We used at most 40 iterations and a relative residual-change tolerance of $10^{-10}$.

Rotational invariants reconstructed from the converged coefficients [Eq.~(\ref{eq:RotInvsfromC})] were compared with independent conventional estimates from fully sampled multi-shell data. Analyses used full WM and GM regions of interest segmented with FreeSurfer \cite{FISCHL2012} and additional WM regions from the JHU white-matter atlas \cite{MORI2005}.

All estimation steps were implemented in MATLAB (R2021a, MathWorks, Natick, Massachusetts) in the \texttt{ZSIqspace} class. The code is available as part of the ZSI toolbox at \mbox{\url{https://github.com/NYU-DiffusionMRI}}.

\section{Results}\label{s:Results}
\noindent
We first examined the singular values in the WM and GM signals (Fig.~\ref{fig:svd_multiplets_validation}). In both tissues, the dominant components formed approximate $(2\ell+1)$-fold groups consistent with the even SH degrees. These observations support the low-dimensional, separable angular structure predicted by spherical convolution, the central hypothesis underlying ZSI.

Figure~\ref{fig:kernel_chebyshev_validation} evaluates the complementary requirement that the fixed basis functions $u^{(\ell)}_n$ approximate the acquisition dependence of the kernel projections $\mathcal K_\ell$. The basis accurately represented the tested kernels both inside and outside the training library, with approximation errors decreasing as additional modes were retained. This behavior supports using the fixed functions to represent responses beyond those used to construct the library.

Using the fixed SVD basis, we estimated $\widehat\gamma_{n\ell m}$ jointly from the acquired measurements and reconstructed the rotational invariants $\widehat S_\ell(b)$ via Eq.~(\ref{eq:RotInvsfromC}). Representative rotational invariant maps and comparisons with the fully sampled multi-shell reference are shown in Fig.~\ref{fig:rotinvs_validation_scatter}. ZSI estimates closely matched the reference across the evaluated diffusion weightings, as illustrated by the voxelwise scatter plots. Thus, agreement with conventional shell-based estimation was obtained despite acquiring only one direction at each $(b,\Delta)$ setting in the ZSI protocol.

\begin{figure*}[htbp]
	\includegraphics[width=\textwidth]{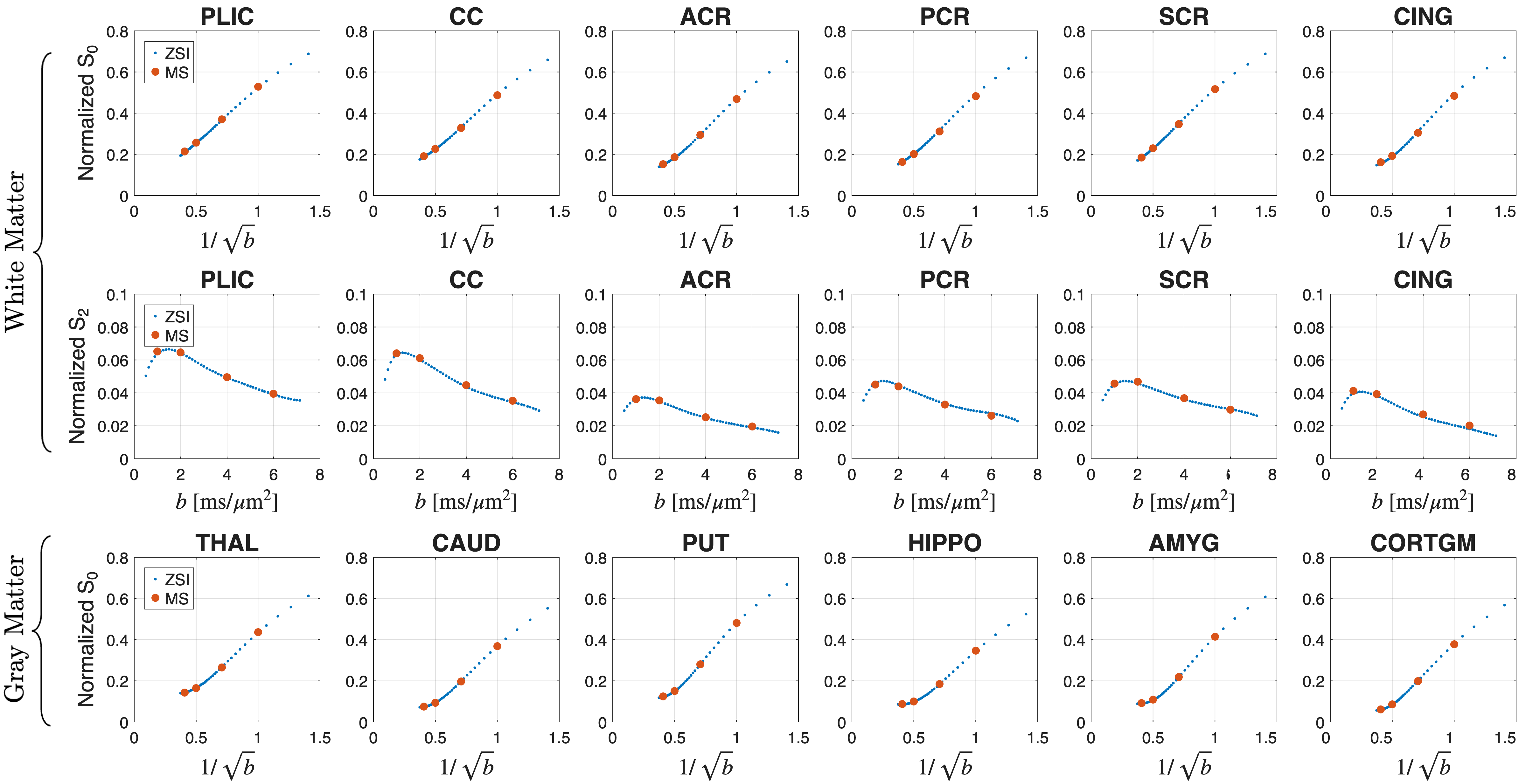}
	\caption{Regional rotational invariants from ZSI (blue) and the independent MS reference (orange), evaluated at $\Delta=84\,\mathrm{ms}$. The top and middle rows show WM $S_0$ and $S_2$, respectively; the bottom row shows GM $S_0$. Spherical means are plotted against $1/\sqrt{b}$ and $S_2$ against $b$, with $b$ in $\mathrm{ms}/\mu\mathrm{m}^2$. Each point is the mean over the fitted voxels in that ROI. PLIC, posterior limb of the internal capsule; CC, corpus callosum; ACR/PCR/SCR, anterior/posterior/superior corona radiata; CING, cingulum; THAL, thalamus; CAUD, caudate; PUT, putamen; HIPPO, hippocampus; AMYG, amygdala; CORTGM, cortical gray matter.}
	\label{fig:rotinvs_b_Delta}
\end{figure*}

Figure~\ref{fig:rotinvs_b_Delta} shows the dependence of the reconstructed invariants on diffusion weighting in representative WM and GM regions. The spherical mean $\widehat S_0$ exhibited smooth high-$b$ behavior consistent with the reported $b^{-1/2}$ dependence in WM \cite{VERAART2019} and the expansion $a_0b^{-1/2}+a_1b^{-3/2}+\cdots$ in GM \cite{VERAART2020}. Residual differences from the multi-shell reference were most apparent at high $b$, where reference estimates may be affected by residual noise-floor bias.

\begin{figure}[htbp]
	\centering
	\includegraphics[width=\columnwidth]{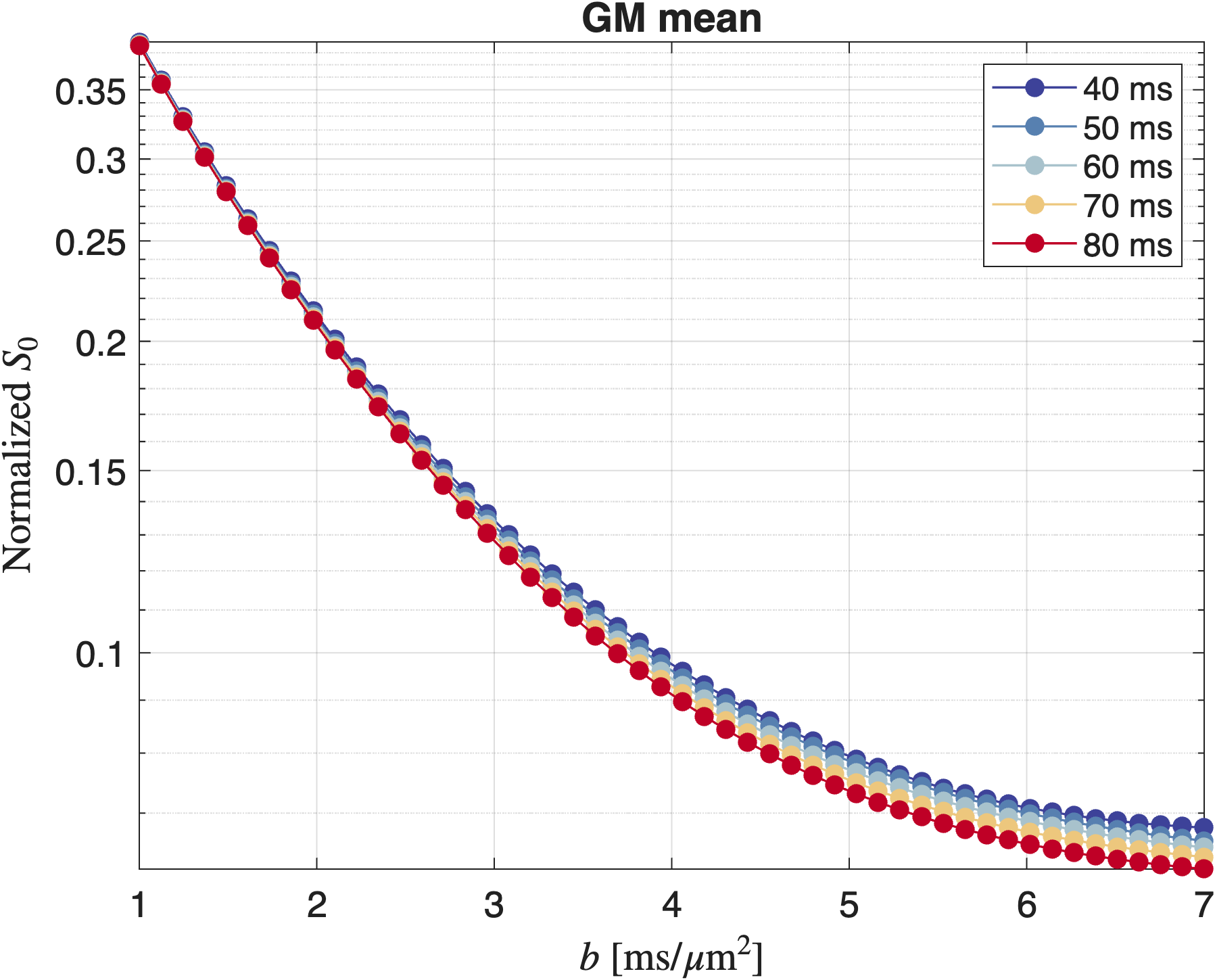}
	\caption{Diffusion-time dependence of the reconstructed GM spherical mean. Each series shows the GM-averaged normalized $\widehat S_0(b,\Delta)$ from the ZSI fit evaluated at diffusion times between 40 and 80\,ms. At a given diffusion weighting, the reconstructed spherical mean decreases with increasing diffusion time.}
	\label{fig:gm_time_dependence}
\end{figure}

The joint reconstruction allowed us to finely sample the diffusion-time dependence of the GM spherical mean (Fig.~\ref{fig:gm_time_dependence}). At fixed $b$, $\widehat S_0(b,\Delta)$ decreased as $\Delta$ increased from 40 to 80\,ms. This demonstrates that the reconstructed invariants retained sensitivity to diffusion time despite the absence of fully sampled shells at each setting.

\begin{figure*}[htbp]
	\includegraphics[width=\textwidth]{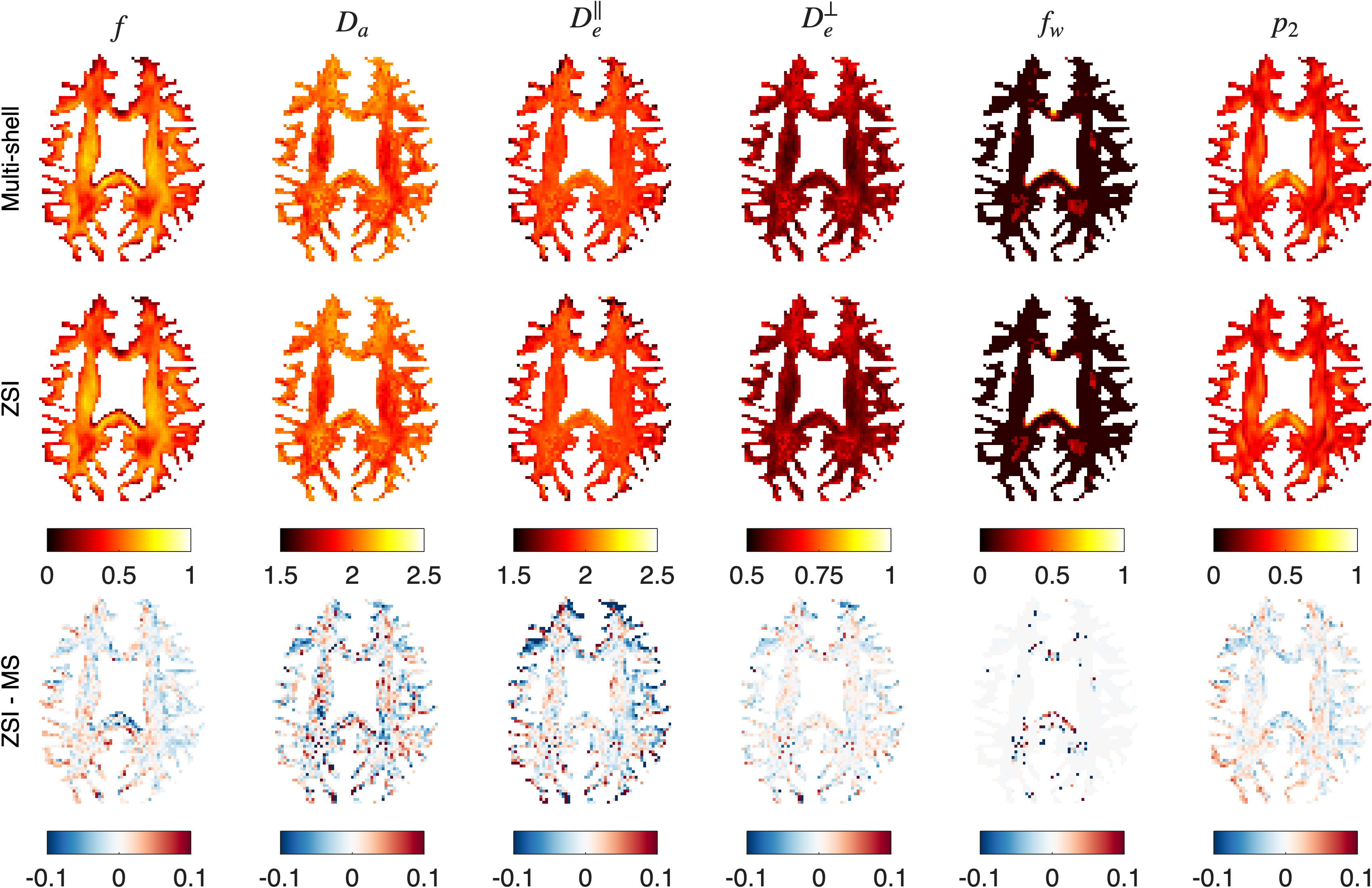}
	\caption{Standard Model parameter maps in WM, estimated from the MS reference invariants (top row) and the reconstructed ZSI invariants (middle row). The bottom row shows ZSI minus MS. Columns show the intra-neurite fraction $f$, intra-neurite diffusivity $D_a$, extra-neurite diffusivities $D_e^{\parallel}$ and $D_e^{\perp}$, free-water fraction $f_w$, and FOD anisotropy $p_2$. Diffusivities are in $\mu\mathrm{m}^2/\mathrm{ms}$.}
	\label{fig:model_fits}
\end{figure*}

Finally, we used the reconstructed invariants for downstream microstructural analysis. Standard Model parameters in WM were estimated from both the ZSI invariants and the fully sampled multi-shell reference \citep{COELHO2022}. The resulting parameter maps showed similar spatial patterns and physiologically plausible values across major white matter regions (Fig.~\ref{fig:model_fits}).

\section{Discussion}\label{s:Discussion}
\noindent
We demonstrated the \textit{in vivo} recovery of diffusion MRI rotational invariants across 550 distinct $(b,\Delta)$ combinations without acquiring fully sampled shells. ZSI combines the shared angular structure of spherical convolution with a fixed, low-dimensional representation of the kernel's acquisition dependence. The coefficients 
(\ref{eq:gamma_fact})
encode both dependencies and are estimated jointly from all measurements within each voxel. Their estimated values then yield $\widehat S_\ell(b)$ directly, without constraining to a prescribed biophysical kernel model during reconstruction.

This formulation is particularly useful for multidimensional acquisitions. Repeating a full set of gradient directions at every combination of diffusion weighting, diffusion time, tensor shape, or relaxation weighting limits the acquisition space that can be explored within a given scan time. By combining information across settings, ZSI allows measurements to be distributed over these scalar dimensions while retaining sufficient angular information in the acquisition as a whole. It therefore offers a way to reduce repeated directional sampling in multidimensional diffusion MRI \citep{VERAART2017,LAMPINEN2020,MARTIN2021,BENJAMINI2021,COELHO2022,COELHO2024,JELESCU2022,OLESEN2022}.

The key insight underlying the present ZSI formulation is that fixed basis functions are sufficiently flexible to approximate kernel responses beyond those used for training (Fig.~\ref{fig:kernel_chebyshev_validation}). This transfer suggests that physically realistic $\mathcal K_\ell(b)$ share a compact function space over the acquisition range, despite differences in their microstructural origin. It therefore motivates learning the basis once from simulated kernels and holding it fixed during voxelwise estimation.

In contrast, the original ZSI approach \cite{COELHO2023} estimated the basis functions from the measured signals, introducing uncertainty from the finite SNR and composition of the sampled voxel ensemble. Identifying the angular structure through that empirical SVD also relied on approximate statistical isotropy, which can be difficult to achieve in some tissues. The flexibility demonstrated here removes the need to estimate the basis from each dataset, avoiding this source of uncertainty and potentially improving the SNR of the estimated coefficients.

ZSI reconstructs the signal SH coefficients and their rotational invariants without requiring a specific microstructural model. Recovering the FOD, however, requires resolving the degree-dependent scaling ambiguity between $s^{(\ell)}_n v^{(\ell)}_n$ and $p_{\ell m}$. Specifying a functional form for the kernel projections $\mathcal K_\ell(b\mid\xi)$ provides a route to resolving this ambiguity: once the kernel parameters are identified, the FOD coefficients follow from Eq.~(\ref{eq:SHfactorization}) for degrees with nonzero kernel response.

The decrease in the reconstructed GM spherical mean with increasing $\Delta$ at fixed $b$ (Fig.~\ref{fig:gm_time_dependence}) is consistent with the exchange-sensitive signal behavior reported in GM \cite{JELESCU2022,OLESEN2022}. Recovering this dependence illustrates the value of distributing measurements across diffusion weighting and diffusion time while estimating the invariants jointly. The time-dependent basis includes restriction-sensitive SANDI and exchange-sensitive NEXI responses. This flexibility permits reconstruction of different time dependences. Additional independent time-resolved measurements are needed to validate the magnitude of the observed dependence and distinguish its possible mechanisms.

Higher-order invariants generally have smaller amplitudes and are more difficult to estimate reliably, particularly in regions with greater orientation dispersion \cite{NOVIKOV2018,COELHO2022,CORONADO2024}. By pooling information across acquisition settings when estimating $\gamma_{n\ell m}$, ZSI can stabilize invariant estimation where independent shellwise estimation is poorly determined. The uncertainty of $\widehat S_\ell(b)$ therefore depends on the complete acquisition and the fixed-basis representation. Although this shared fit can reduce uncertainty, taking the norm of noisy SH coefficients can still introduce bias in the estimated invariants.

ZSI assumes that fiber populations within a voxel share an axially symmetric response kernel. Differences in kernel properties or partial-volume mixtures without a common FOD across acquisition settings can violate the rank-one structure of $\gamma_{n\ell m}$ at fixed $\ell$, although multiple compartments remain compatible with the framework when they share an FOD. Reconstruction accuracy also depends on the offline library, the number of retained basis functions $N_\ell$, the maximum SH degree, regularization, and adequate sampling across directions and scalar acquisition coordinates. The unseen-kernel tests support transfer over the evaluated responses and acquisition ranges by showing reasonable accuracy outside them. Future work can optimize the joint sampling of acquisition coordinates and directions, although preliminary comparisons suggested that random assignment of gradient directions and diffusion weightings performed well relative to simple repulsion-based sampling schemes.

\section{Conclusion}\label{s:Conclusion}
\noindent
We introduced Zero-Shell Imaging (ZSI), a framework that enables the recovery of diffusion MRI rotational invariants from sparsely-sampled q-space data.  By exploiting the low-rank structure implied by the spherical convolution between the microstructural kernel and the fiber orientation distribution function, ZSI jointly reconstructs the radial and angular signal dependence without requiring fully sampled angular shells. We represent the signal using a fixed dictionary of separable radial–angular basis functions and estimate its coefficients voxelwise through a bilinear formulation that enforces rank-one structure at each SH degree.

Using single-direction measurements, we reconstructed rotational invariants across 550 distinct \((b,\,\Delta)\) combinations \textit{in vivo}. We achieved close voxelwise agreement with conventional multi-shell validation data, with differences broadly comparable to the estimated reference noise levels, while reducing acquisition time by more than an order of magnitude relative to complete shell coverage of the same acquisition settings. These results demonstrate that the signal information relevant for microstructural modeling can be extracted even under high angular undersampling.

Beyond q-space, ZSI provides a kernel-agnostic representation that naturally extends to joint k–q-space undersampling{\cite{COELHO2027}} and motion-robust reconstruction. This capability enables multidimensional diffusion MRI protocols that simultaneously vary diffusion weightings, diffusion times, and echo times within clinically feasible scan times.

More broadly, ZSI shifts the emphasis from dense angular sampling toward efficiently capturing the fundamental degrees of freedom that govern tissue microstructure. In doing so, it establishes a foundation for a new class of information-optimal diffusion MRI acquisitions that bridge microstructural modeling and image reconstruction.

\section*{Acknowledgments}
This work has been supported by NIH under NINDS award R01 NS088040 and NIBIB awards R01 EB027075, P41 EB017183, K99 EB036080, and R00 EB036080. The authors are grateful to Sune Jespersen and Jelle Veraart for fruitful discussions and to Thorsten Feiweier for providing the WIP-511E sequence.

\subsection*{Conflict of interest}
EF, DSN, and NYU School of Medicine are stock holders of MicSi, Inc. --- post-processing tools for advanced MRI methods. SC, EF, and DSN are co-inventors in technology related to this research; US patent 13638533.

\bibliography{Coelho_bibliography_2026_merged.bib}

\begin{thebibliography}{10}

\bibitem{JONES2010}
Jones Derek~K. {\it Diffusion {MRI}}.
\newblock Oxford University Press; 2010.

\bibitem{BEAULIEU2002}
Beaulieu Christian. The basis of anisotropic water diffusion in the nervous
  system -- a technical review.  {\it NMR in Biomedicine.
  }2002;15(7-8):435-455.

\bibitem{KISELEV2017}
Kiselev Valerij~G.. Fundamentals of diffusion {MRI} physics.  {\it {NMR} in
  Biomedicine. }2017;30:1--18.

\bibitem{JELESCU2017}
Jelescu Ileana~O., Budde Matthew~D.. Design and Validation of Diffusion {MRI}
  Models of White Matter.  {\it Frontiers in Physics. }2017;5:61.

\bibitem{NOVIKOV2019}
Novikov Dmitry~S., Fieremans Els, Jespersen Sune~N., Kiselev Valerij~G..
  Quantifying brain microstructure with diffusion {MRI}: Theory and parameter
  estimation.  {\it NMR in Biomedicine. }2019;:e3998.

\bibitem{ALEXANDER2019}
Alexander Daniel~C., Dyrby Tim~B., Nilsson Markus, Zhang Hui. Imaging brain
  microstructure with diffusion {MRI}: practicality and applications.  {\it NMR
  in Biomedicine. }2019;32(4):e3841.

\bibitem{NOVIKOV2021}
Novikov Dmitry~S.. The present and the future of microstructure {MRI}: From a
  paradigm shift to normal science.  {\it Journal of Neuroscience Methods.
  }2021;351:108947.

\bibitem{KISELEV2021}
Kiselev Valerij~G.. Microstructure with diffusion {MRI}: what scale we are
  sensitive to?.  {\it Journal of Neuroscience Methods. }2021;347:108910.

\bibitem{WEISKOPF2021}
Weiskopf Nikolaus, Edwards Luke~J., Helms Gunther, Mohammadi Siawoosh, Kirilina
  Evgeniya. Quantitative magnetic resonance imaging of brain anatomy and in
  vivo histology.  {\it Nature Reviews Physics. }2021;3(8):570--588.

\bibitem{LAMPINEN2023}
Lampinen Bj{\"o}rn, Szczepankiewicz Filip, L{\"a}tt Jimmy, Knutsson Linda,
  M{\aa}rtensson Johan, Bj{\"o}rkman-Burtscher Isabella~M., {van Westen}
  Danielle, Sundgren Pia~C., St{\aa}hlberg Freddy, Nilsson Markus. Probing
  brain tissue microstructure with MRI: principles, challenges, and the role of
  multidimensional diffusion-relaxation encoding.  {\it NeuroImage.
  }2023;282:120338.

\bibitem{ASSAF2008b}
Assaf Yaniv. Can we use diffusion {MRI} as a bio-marker of neurodegenerative
  processes?.  {\it BioEssays. }2008;30(11-12):1235-1245.

\bibitem{JONES1999}
Jones D.K., Horsfield M.A., Simmons A.. Optimal strategies for measuring
  diffusion in anisotropic systems by magnetic resonance imaging.  {\it
  Magnetic Resonance in Medicine. }1999;42(3):515-525.

\bibitem{JESPERSEN2013}
Jespersen Sune~N{\o}rh{\o}j, Lundell Henrik, S{\o}nderby Casper~Kaae, Dyrby
  Tim~B.. Orientationally invariant metrics of apparent compartment
  eccentricity from double pulsed field gradient diffusion experiments.  {\it
  NMR in Biomedicine. }2013;26:1647--1662.

\bibitem{KADEN2016}
Kaden Enrico, Kelm Nathaniel~D., Carson Robert~P., Does Mark~D., Alexander
  Daniel~C.. Multi-compartment microscopic diffusion imaging.  {\it NeuroImage.
  }2016;139:346-359.

\bibitem{MIRZAALIAN2016}
Mirzaalian H., Ning L., Savadjiev P., et al. Inter-site and inter-scanner
  diffusion MRI data harmonization.  {\it NeuroImage. }2016;135:311-323.

\bibitem{REISERT2017}
Reisert Marco, Kellner Elias, Dhital Bibek, Hennig J{\"u}rgen, Kiselev
  Valerij~G.. Disentangling micro from mesostructure by diffusion {MRI}: A
  {Bayesian} approach.  {\it NeuroImage. }2017;147:964 - 975.

\bibitem{NOVIKOV2018}
Novikov Dmitry~S., Veraart Jelle, Jelescu Ileana~O., Fieremans Els.
  Rotationally-invariant mapping of scalar and orientational metrics of
  neuronal microstructure with diffusion {MRI}.  {\it NeuroImage. }2018;174:518
  - 538.

\bibitem{COELHO2023}
Coelho Santiago, Fieremans Els, Novikov Dmitry~S.. {Zero}-shell diffusion
  {MRI}: {F}ocus on microstructure by decoupling fiber orientations.  In:
  Proceedings of the International Society for Magnetic Resonance in Medicine
  31, abstract 0972; 2023.
\newblock doi:10.58530/2023/0972.

\bibitem{COELHO2027}
Coelho Santiago, Wong Jeffery, Keerthivasan Mahesh, Dubovan Paul~I., Pfeuffer
  Josef, Picard Camille, Fieremans Els, Novikov Dmitry~S.. Undersampling in k-q
  space: where parallel imaging meets tissue microstructure for zero-shell
  diffusion {MRI} reconstruction.  In: Proceedings of the International Society
  for Magnetic Resonance in Medicine; 2027 (submitted).

\bibitem{TOURNIER2004}
Tournier J.~Donald, Calamante Fernando, Gadian David~G., Connelly Alan. Direct
  estimation of the fiber orientation density function from diffusion-weighted
  {MRI} data using spherical deconvolution.  {\it NeuroImage.
  }2004;23:1176--1185.

\bibitem{ANDERSON2005}
Anderson Adam~W.. Measurement of fiber orientation distributions using high
  angular resolution diffusion imaging.  {\it Magnetic Resonance in Medicine.
  }2005;54(5):1194-1206.

\bibitem{TOURNIER2007}
Tournier J-Donald, Calamante Fernando, Connelly Alan. Robust determination of
  the fibre orientation distribution in diffusion MRI: Non-negativity
  constrained super-resolved spherical deconvolution.  {\it NeuroImage.
  }2007;35(4):1459-1472.

\bibitem{JEURISSEN2014}
Jeurissen Ben, Tournier Jacques-Donald, Dhollander Thijs, Connelly Alan,
  Sijbers Jan. Multi-tissue constrained spherical deconvolution for improved
  analysis of multi-shell diffusion MRI data.  {\it NeuroImage.
  }2014;103:411-426.

\bibitem{RACAH1942}
Racah Giulio. Theory of Complex Spectra. II.  {\it Phys. Rev..
  }1942;62:438--462.

\bibitem{CORY1990}
Cory D.~G., Garroway A.~N., Miller J.~B.. Applications of spin transport as a
  probe of local geometry.  {\it Polymer Preprints. }1990;31:149.

\bibitem{WESTIN2016}
Westin Carl-Fredrik, Knutsson Hans, Pasternak Ofer, et al. q-space trajectory
  imaging for multidimensional diffusion {MRI} of the human brain.  {\it
  NeuroImage. }2016;135:345--362.

\bibitem{COELHO2019}
{Coelho} Santiago, {Pozo} Jose~M., {Jespersen} Sune~N., {Jones} Derek~K.,
  {Frangi} Alejandro~F.. Resolving degeneracy in diffusion {MRI} biophysical
  model parameter estimation using double diffusion encoding.  {\it Magnetic
  Resonance in Medicine. }2019;82:395--410.

\bibitem{REISERT2019}
Reisert Marco, Kiselev Valerij~G., Dhital Bibek. A unique analytical solution
  of the white matter standard model using linear and planar encodings.  {\it
  Magnetic Resonance in Medicine. }2019;81:3819--3825.

\bibitem{COELHO2022}
Coelho Santiago, Baete Steven~H., Lemberskiy Gregory, Ades-Aron Benjamin,
  Barrol Genevieve, Veraart Jelle, Novikov Dmitry~S., Fieremans Els.
  Reproducibility of the {Standard} {Model} of diffusion in white matter on
  clinical {MRI} systems.  {\it NeuroImage. }2022;257:119290.

\bibitem{VERAART2017}
Veraart Jelle, Novikov Dmitry~S., Fieremans Els. {TE} dependent {Diffusion}
  {Imaging} ({TEdDI}) distinguishes between compartmental {T2} relaxation
  times.  {\it NeuroImage. }2018;182:360--369.

\bibitem{LAMPINEN2020}
Lampinen Bj{\"o}rn, Szczepankiewicz Filip, M{\aa}rtensson Johan, Westen
  Danielle, Hansson Oskar, Westin Carl-Fredrik, Nilsson Markus. Towards
  unconstrained compartment modeling in white matter using diffusion-relaxation
  {MRI} with tensor-valued diffusion encoding.  {\it Magnetic Resonance in
  Medicine. }2020;84(3):1605-1623.

\bibitem{COELHO2024}
Coelho Santiago, Liao Ying, Szczepankiewicz Filip, Veraart Jelle, Chung Sohae,
  Lui Yvonne~W., Novikov Dmitry~S., Fieremans Els. Assessment of Precision and
  Accuracy of Brain White Matter Microstructure using Combined Diffusion MRI
  and Relaxometry.  {\it Human Brain Mapping. }2024;-:-.

\bibitem{NOVIKOV2014}
Novikov Dmitry~S, Jensen Jens~H, Helpern Joseph~A, Fieremans Els. {Revealing
  mesoscopic structural universality with diffusion.}.  {\it Proceedings of the
  National Academy of Sciences of the United States of America.
  }2014;111(14):5088--93.

\bibitem{LEE2018}
Lee Hong-Hsi, Fieremans Els, Novikov Dmitry~S.. LEMONADE (t): exact relation of
  time-dependent diffusion signal moments to neuronal microstructure..  In:
  Proceedings of the International Society of Magnetic Resonance in Medicine;
  2018.

\bibitem{LEE2020}
Lee Hong-Hsi, Papaioannou Antonios, Kim Sung-Lyoung, Novikov Dmitry~S.,
  Fieremans Els. A time-dependent diffusion {MRI} signature of axon caliber
  variations and beading.  {\it Communications Biology. }2020;3(354):1-13.

\bibitem{LEE2020b}
Lee Hong-Hsi, Papaioannou Antonios, Novikov Dmitry~S., Fieremans Els. In vivo
  observation and biophysical interpretation of time-dependent diffusion in
  human cortical gray matter.  {\it NeuroImage. }2020;222:117054.

\bibitem{CHAN2024}
Chan Kwok-Shing, Ma~Yixin, Lee Hansol, Coelho Santiago, Fieremans Els, Novikov
  Dmitry~S., Huang Susie~Y., Lee Hong-Hsi. Time-Dependent Standard Model of
  diffusion in human brain white matter evaluated in vivo on the high gradient
  performance Connectome 2.0 scanner.  In: Proceedings of the International
  Society of Magnetic Resonance in Medicine; 2024.

\bibitem{JELESCU2022}
Jelescu Ileana~O., {de Skowronski} Alexandre, Geffroy Fran{\c c}oise, Palombo
  Marco, Novikov Dmitry~S.. Neurite Exchange Imaging ({NEXI}): A minimal model
  of diffusion in gray matter with inter-compartment water exchange.  {\it
  NeuroImage. }2022;256:119277.

\bibitem{OLESEN2022}
Olesen Jonas~L., {\O}stergaard Leif, Shemesh Noam, Jespersen Sune~N.. Diffusion
  time dependence, power-law scaling, and exchange in gray matter.  {\it
  NeuroImage. }2022;251:118976.

\bibitem{NOVIKOV2023}
Novikov Dmitry~S., Coronado-Leija Ricardo, Fieremans Els. Exchange between
  structurally-disordered compartments..  In: Proceedings of the International
  Society of Magnetic Resonance in Medicine; 2023.

\bibitem{LEE2025}
Lee Hong-Hsi, Novikov Dmitry~S., Fieremans Els, Huang Susie~Y.. Revealing
  membrane integrity and cell size from diffusion kurtosis time dependence.
  {\it Magnetic Resonance in Medicine. }2025;93(3):1329-1347.

\bibitem{CHRISTIAENS2020}
Christiaens Daan, Veraart Jelle, Cordero-Grande Lucilio, Price Anthony~N.,
  Hutter Jana, Hajnal Joseph~V., Tournier J-Donald. On the need for
  bundle-specific microstructure kernels in diffusion MRI.  {\it NeuroImage.
  }2020;208:116460.

\bibitem{COELHO2026}
Coelho Santiago, Lemberskiy Gregory, Zhu Ante, Lee Hong-Hsi, Abad Nastaren, Foo
  Thomas K.~F., Fieremans Els, Novikov Dmitry~S.. What If Each Voxel Were
  Measured With a Different Diffusion Protocol?.  {\it Magnetic Resonance in
  Medicine. };95(4):2277-2290.

\bibitem{QUINN2019}
Quinn Katherine~N., Wilber Heather, Townsend Alex, Sethna James~P.. Chebyshev
  Approximation and the Global Geometry of Model Predictions.  {\it Phys. Rev.
  Lett.. }2019;122:158302.

\bibitem{LEMBERSKIY2019}
Lemberskiy Gregory, Baete Steven, Veraart Jelle, Shepherd Timothy, Fieremans
  Els, Novikov Dmitry~S. Achieving sub-mm clinical diffusion {MRI} resolution
  by removing noise during reconstruction using random matrix theory.  {\it In
  Proceedings 27th Scientific Meeting, 0770, International Society for Magnetic
  Resonance in Medicine, Montreal, Canada, 2019. }2019;.

\bibitem{VERAART2016}
Veraart Jelle, Fieremans Els, Novikov Dmitry~S.. Diffusion {MRI} noise mapping
  using random matrix theory.  {\it Magnetic Resonance in Medicine.
  }2016;76(5):1582-1593.

\bibitem{LEE2021}
Lee Hong-Hsi, Novikov Dmitry~S., Fieremans Els. Removal of partial
  Fourier-induced Gibbs (RPG) ringing artifacts in {MRI}.  {\it Magnetic
  Resonance in Medicine. }2021;86(5):2733-2750.

\bibitem{NILSSON2015}
Nilsson Markus, Szczepankiewicz Filip, Westen Danielle, Hansson Oskar.
  Extrapolation-Based References Improve Motion and Eddy-Current Correction of
  High B-Value DWI Data: Application in Parkinson’s Disease Dementia.  {\it
  PLOS ONE. }2015;10(11):1-22.

\bibitem{PALOMBO2020}
Palombo Marco, Ianus Andrada, Guerreri Michele, Nunes Daniel, Alexander
  Daniel~C., Shemesh Noam, Zhang Hui. {SANDI}: A compartment-based model for
  non-invasive apparent soma and neurite imaging by diffusion {MRI}.  {\it
  NeuroImage. }2020;215:116835.

\bibitem{NEUMAN1974}
Neuman C.~H.. Spin echo of spins diffusing in a bounded medium.  {\it The
  Journal of Chemical Physics. }1974;60:4508--4511.

\bibitem{FISCHL2012}
Fischl Bruce. FreeSurfer.  {\it NeuroImage. }2012;62(2):774-781.
\newblock 20 YEARS OF fMRI.

\bibitem{MORI2005}
Mori Susumu, Wakana S., Nagae-Poetscher L.~M., Zijl Peter C.~M.. MRI Atlas of
  Human White Matter.  {\it American Journal of Neuroradiology.
  }2006;27(6):1384--1385.

\bibitem{VERAART2019}
Veraart Jelle, Fieremans Els, Novikov Dmitry~S.. On the scaling behavior of
  water diffusion in human brain white matter.  {\it NeuroImage.
  }2019;185:379--387.

\bibitem{VERAART2020}
Veraart Jelle, Nunes Daniel, Rudrapatna Umesh, Fieremans Els, Jones Derek~K,
  Novikov Dmitry~S, Shemesh Noam. Noninvasive quantification of axon radii
  using diffusion {MRI}.  {\it eLife. }2020;9:e49855.

\bibitem{MARTIN2021}
Martin Jan, Reymbaut Alexis, Schmidt Manuel, Doerfler Arnd, Uder Michael, Laun
  Frederik~Bernd, Topgaard Daniel. Nonparametric {D-R1-R2} distribution {MRI}
  of the living human brain.  {\it NeuroImage. }2021;245:118753.

\bibitem{BENJAMINI2021}
Benjamini Dan, Iacono Diego, Komlosh Michal~E, Perl Daniel~P, Brody David~L,
  Basser Peter~J. Diffuse axonal injury has a characteristic multidimensional
  {MRI} signature in the human brain.  {\it Brain. }2021;144(3):800-816.

\bibitem{CORONADO2024}
Coronado-Leija Ricardo, Abdollahzadeh Ali, Lee Hong-Hsi, et al. {Volume
  electron microscopy in injured rat brain validates white matter
  microstructure metrics from diffusion MRI}.  {\it Imaging Neuroscience.
  }2024;2:1-20.

\end{thebibliography}

\end{document}